\documentclass[paper]{ieice}
\IfFileExists{latexml.sty}{\usepackage{latexml}}{\newif\iflatexml}
\usepackage{graphicx}
\usepackage[fleqn]{amsmath}
\usepackage{newtxtext}
\begingroup
  \fontencoding{OT1}\fontfamily{qhv}\fontseries{m}\fontshape{n}\selectfont
\endgroup
\DeclareFontShape{OT1}{qhv}{m}{sl}{<->ssub * qhv/m/it}{}
\usepackage[varg]{newtxmath}
\usepackage{booktabs,xurl}
\usepackage[normalem]{ulem}
\iflatexml\else\fi

\makeatletter
\newcommand{\preprintheader}{Preprint submitted to IEICE Transactions on Information and Systems}
\newcommand{\ps@arxiv}{
  \let\@mkboth\@gobbletwo
  \def\@oddhead{{\scriptsize\preprintheader}\hfil{\footnotesize\thepage}}
  \def\@evenhead{{\footnotesize\thepage}\hfil{\scriptsize\preprintheader}}
  \let\@oddfoot\@empty
  \let\@evenfoot\@empty
}
\let\ps@ieice\ps@arxiv
\let\@DOI\@empty
\makeatother
\iflatexml
\title{An Empirical Evaluation of CWE-Specific Experts for Line-Level Vulnerability Localization}
\usepackage{authblk}
\author[1]{Kazuma Yamasaki\\yamasaki.kazuma.yj9@naist.ac.jp}
\author[2]{Kazumasa Shimari\\shimari@wakayama-u.ac.jp}
\author[1]{Kenichi Matsumoto\\matumoto@is.naist.jp}
\affil[1]{Graduate School of Science and Technology, Nara Institute of Science and Technology, Nara, Japan}
\affil[2]{Graduate School of Systems Engineering, Wakayama University, Wakayama, Japan}
\newenvironment{summary}{\begin{abstract}}{\end{abstract}}
\newcommand{\profile}[3][]{%
  \par\noindent\includegraphics[width=25mm]{#1}\par
  \noindent\textbf{#2} #3\par}
\else
\field{D}
\title[CWE-Specific Experts for Line-Level Vulnerability Localization]{An Empirical Evaluation of CWE-Specific Experts for Line-Level Vulnerability Localization}
\authorlist{\authorentry[yamasaki.kazuma.yj9@naist.ac.jp]{Kazuma Yamasaki}{s}{naist}
  \authorentry[shimari@wakayama-u.ac.jp]{Kazumasa Shimari}{n}{wakayama}
  \authorentry[matumoto@is.naist.jp]{Kenichi Matsumoto}{f}{naist}
}
\affiliate[naist]{Graduate School of Science and Technology, Nara Institute of Science and Technology, Nara, Japan}
\affiliate[wakayama]{Graduate School of Systems Engineering, Wakayama University, Wakayama, Japan}
\fi
\begin{document}
\raggedbottom
\maketitle
\begin{summary}
This study investigates whether mixture-of-experts (MoE) architectures that combine models trained for individual Common Weakness Enumeration (CWE) categories improve line-level vulnerability localization.
Automated vulnerability detection helps developers screen large codebases for potentially vulnerable functions. To fix a vulnerability, developers also need to narrow down which lines to inspect after a vulnerable function has been detected.
Prior work has reported that MoE can improve function-level vulnerability detection, motivating us to test whether it can also improve line-level localization within vulnerable functions.
We compared two MoE architectures with a conventional single model. MoE-Exclude omitted vulnerable functions outside each expert's assigned CWE from training. MoE-OneHot used both non-vulnerable functions and vulnerable functions from the other target CWEs as negative examples for each expert.
We selected the five most frequent known CWEs among vulnerable functions in each BigVul dataset.
We evaluated 300 vulnerable functions under the original split and 330 under a project-disjoint split, requiring each function to belong to a target CWE and have at least one labeled vulnerable line among the scored candidate lines.
We ranked lines using LineVul-based scoring and averaged the results over five training seeds.
Neither MoE architecture consistently improved line-level vulnerability localization over the single model. Across the two splits, the largest absolute differences from the single model were 0.0008 in Line AP and 0.33 percentage points in Top-1 accuracy.
The experts' line rankings closely agreed with each other and with those of the single model.
Ranking lines by token count alone also outperformed the single model's attention-based ranking on all three metrics on both splits.
These results suggest that, under LineVul-based scoring, CWE-specific experts offer little practical advantage over a single model for line-level vulnerability localization, despite their additional training cost.
\end{summary}
\begin{keywords}
Vulnerability Localization, Common Weakness Enumeration, Mixture of Experts, Large Language Models
\end{keywords}

\section{Introduction}\label{sec:introduction}
Detecting and fixing vulnerabilities is an important part of developing and maintaining secure software. Exploited vulnerabilities can expose sensitive information~\cite{GAO2018Equifax}, and vulnerabilities in open-source software can remain in a codebase for years before they are fixed~\cite{Li2017SecurityPatches}. Detecting vulnerabilities early gives developers an opportunity to fix them before the affected code is deployed.

Automated vulnerability detection methods can help developers screen large codebases for potentially vulnerable code~\cite{Zhou2025LLMVulnerabilitySurvey}. Function-level detection narrows the search to functions that may contain a vulnerability. To prepare a fix, developers still need to identify which lines within a flagged function to inspect. Line-level localization supports this step by ranking candidate lines, as in LineVul~\cite{Fu2022LineVul}.

Mixture-of-experts (MoE) architectures have attracted interest in software vulnerability detection~\cite{Yang2025MoEVD,Wu2025SparseMoE}. In an MoE architecture, a router selects specialized models for each input~\cite{Shazeer2017SparselyGatedMoE}. For example, MoEVD predicts the likely Common Weakness Enumeration (CWE) categories for a function and routes it to experts trained for those categories. Yang et al. reported that this architecture improved function-level vulnerability detection~\cite{Yang2025MoEVD}. If vulnerabilities in different CWE categories exhibit distinct code patterns, specializing models by CWE could also change which lines they rank highly within a function. Whether this specialization improves line-level localization remains unclear.

We compare two MoE architectures with CWE-specific experts against a single model trained across CWE categories. We use the same LineVul-based scoring procedure across architectures and examine both localization performance and the line rankings produced by the experts. We ask the following research questions.

\begin{itemize}
\item \textbf{RQ1:} Does an MoE architecture improve line-level vulnerability localization performance?
\item \textbf{RQ2:} How do experts trained for specific CWE categories behave?
\end{itemize}

\noindent\textbf{\uline{Contributions.}}
This study offers two findings about the value of CWE-specific experts for line-level vulnerability localization and the scoring method used for this task.
First, under LineVul-based scoring, architectures with CWE-specific experts performed comparably to a single model.
When the goal is to narrow down which lines within a function to inspect, this result provides little justification for the additional cost of training the experts.
Second, LineVul's attention-based rankings were strongly correlated with rankings based on per-line token counts, and ranking by token count alone yielded better performance on every metric we evaluated.
This finding identifies a limitation of LineVul's scoring method for prioritizing lines within known vulnerable functions.

\noindent\textbf{\uline{Open Science.}}
To support reproducibility, we provide links to three sets of research artifacts.
The experimental scripts are available on GitHub.\footnote{\url{https://github.com/NAIST-SE/LineVul-MoE}}
The weights of 110 fine-tuned checkpoints are available on Hugging Face.\footnote{\url{https://huggingface.co/Hietan/LineVul-MoE}}
The data, predictions, and aggregated results are stored in a Hugging Face dataset repository.\footnote{\url{https://huggingface.co/datasets/Hietan/LineVul-MoE_Data}}

\noindent\textbf{\uline{Paper Organization.}}
The remainder of this paper is organized as follows. Section~\ref{sec:related-work} reviews prior studies on vulnerability remediation in open-source software, line-level vulnerability localization, and MoE architectures for vulnerability detection. Section~\ref{sec:methodology} describes the evaluated architectures. Section~\ref{sec:experiments} describes the research questions, model training, dataset, and evaluation metrics. Section~\ref{sec:results} reports the results for line-level vulnerability localization and the behavior of CWE-specific experts. Section~\ref{sec:discussion} discusses the implications and limitations of our findings. Finally, Section~\ref{sec:conclusion} concludes this paper.

\section{Related Work}\label{sec:related-work}

\subsection{Vulnerability Remediation in Open-Source Software}
Exploiting software vulnerabilities can expose sensitive user information. In the 2017 Equifax breach, attackers exploited an unpatched vulnerability in Apache Struts, an open-source web framework, and gained access to personal information affecting approximately 145.5 million U.S. consumers~\cite{GAO2018Equifax}.

Vulnerabilities in open-source software can persist for years, and repairing them can be difficult. In a study of security patches across 682 open-source projects, Li and Paxson found that about one-third of the vulnerabilities had been introduced more than three years before remediation and that about 7\% of the security fixes failed to fully address the targeted vulnerability~\cite{Li2017SecurityPatches}. These findings underscore the importance of detecting vulnerabilities early so developers can investigate and address them.

To fix a detected vulnerability, developers need to narrow down the lines in the function that require investigation. LineVul helps developers prioritize those lines by ranking them using attention weights from a function-level vulnerability detector~\cite{Fu2022LineVul}. To improve the accuracy of line-level vulnerability localization, we test whether a mixture-of-experts architecture with CWE-specific models ranks vulnerable lines more accurately than a single shared model.

\subsection{Line-Level Vulnerability Localization}
Vulnerability detectors such as SySeVR, Devign, and DeepDFA predict whether a code unit, such as a file or function, is vulnerable~\cite{Li2022SySeVR,Zhou2019Devign,Steenhoek2024DeepDFA}. To act on these predictions, developers need to narrow down the lines or statements that warrant investigation. IVDetect supports this step by ranking statements using data and control dependencies~\cite{Li2021IVDetect}. LineVD formulates statement-level vulnerability detection as node classification on a dependency graph~\cite{Hin2022LineVD}.

LineVul uses the pretrained code language model CodeBERT to detect vulnerable functions and ranks lines within each function using the model's attention weights~\cite{Feng2020CodeBERT,Fu2022LineVul}. At the time of publication, LineVul outperformed the prior methods in its evaluation, reporting 12\%--25\% higher Top-10 accuracy for line-level localization~\cite{Fu2022LineVul}. Subsequent work on HySELoc reported improved line-level localization by combining code sequences, abstract syntax subtrees, and semantic graphs~\cite{Wu2025HySELoc}.
To study line-level localization with language-model-based vulnerability detectors, we adopt LineVul's scoring procedure~\cite{Fu2022LineVul}. It uses attention weights from a detector trained on function-level labels to rank lines within the function.

\subsection{MoE Architectures for Vulnerability Detection}
An MoE architecture consists of multiple components called experts and a router that selects which experts to use for a given input~\cite{Shazeer2017SparselyGatedMoE}.
Different experts can specialize in different patterns in the data.
By selecting experts suited to each input, MoE aims to improve predictive performance over a single model that handles all inputs.
Prior work has used different syntactic patterns to detect different types of vulnerabilities, including library and API calls, array accesses, and pointer operations~\cite{Li2022SySeVR}. An empirical study of Java projects also found that the kinds of code changes made to fix vulnerabilities varied across CWE categories~\cite{Canfora2022Patchworking}. Because a few frequent CWEs account for much of the training data, a model trained jointly on multiple CWEs may fail to learn features that distinguish rare CWEs. MoE addresses this issue by assigning experts to different vulnerability types~\cite{Yang2025MoEVD}.

Yang et al. introduced CWE-specific experts for function-level vulnerability detection in MoEVD~\cite{Yang2025MoEVD}. Its router predicts the CWE groups associated with an input function and uses those predictions to select experts and weight their outputs. On BigVul, MoEVD achieved an F1 score of 0.44, at least 12.8\% higher than the baselines in its evaluation~\cite{Yang2025MoEVD}.

Jiang et al. re-evaluated whether MoEVD's experts could distinguish vulnerable functions in their assigned CWE category from those in other categories. Several experts performed worse when vulnerable functions from other CWE categories were included as negative examples~\cite{Jiang2026RethinkingMoEVD}. To examine whether CWE specialization is reflected in line-level localization, we compare how experts assigned to different CWE categories rank lines within the same vulnerable function.
We then compare the MoE architectures with a single shared model to test whether CWE-specific experts improve line-level vulnerability localization.

\newcommand{\placeArchitecture}{%
\begin{figure*}[t]
  \centering
  \includegraphics[width=\textwidth]{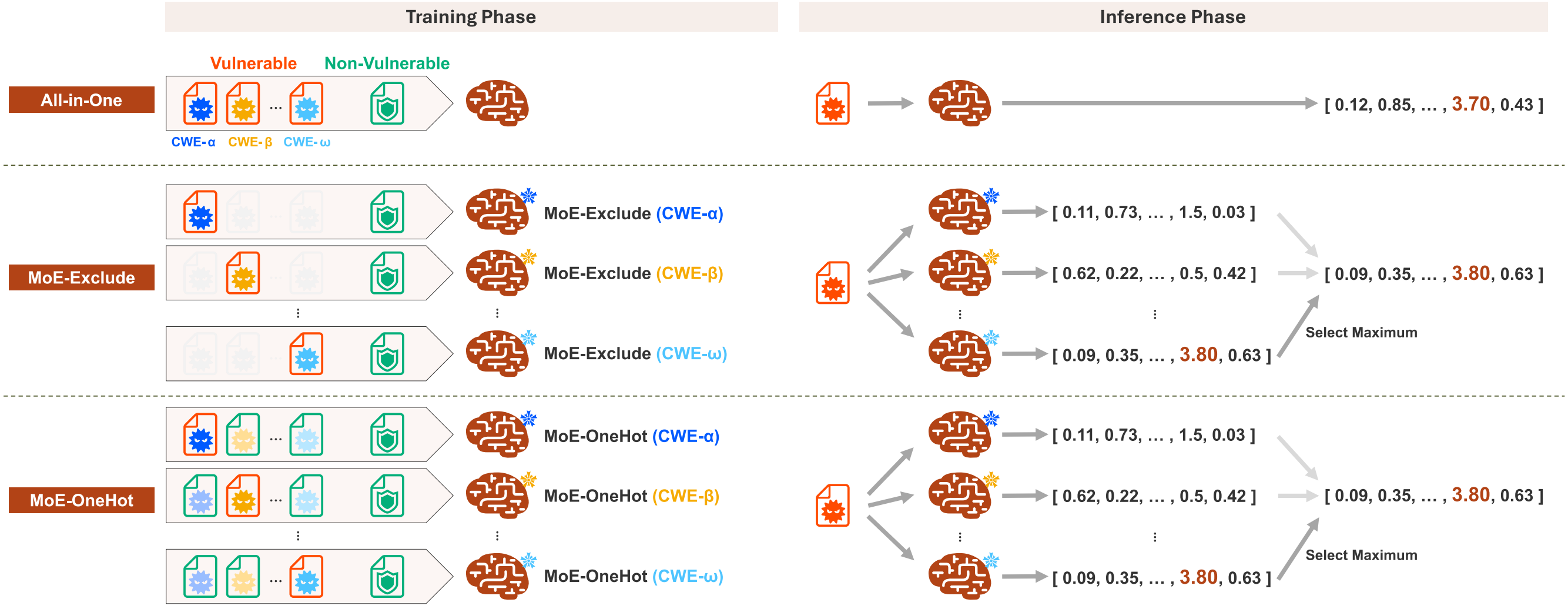}
  \caption{Overall architecture of the evaluated approaches.}
  \label{fig:overall-architecture}
\end{figure*}%
}
\iflatexml\else\placeArchitecture\fi

\section{Methodology}\label{sec:methodology}
To evaluate whether CWE-specific experts improve line-level vulnerability localization, we compare a single-model baseline with two MoE architectures, keeping the model backbone and line-scoring procedure fixed across all three configurations.
To examine how vulnerable functions outside an expert's target CWE affect its behavior, we follow MoEVD~\cite{Yang2025MoEVD} and compare two expert-training strategies: excluding those functions and including them as negative examples.
\begin{itemize}
\item \textbf{All-in-One} is the conventional baseline that trains a single model on all training data.
\item \textbf{MoE-Exclude} trains each expert on a dataset that excludes vulnerable examples outside its target CWE.
\item \textbf{MoE-OneHot} trains each expert with vulnerable functions from its assigned CWE as positives and both non-vulnerable functions and vulnerable functions from the other target CWEs as negatives.
\end{itemize}

We use ``model'' to refer to an individual LLM, including each expert in an MoE architecture. In the original binary labeling, vulnerable functions are positive and non-vulnerable functions are negative.

We follow the training procedure of LineVul~\cite{Fu2022LineVul}, which reported state-of-the-art results for line-level vulnerability localization at the time of publication, and use CodeBERT~\cite{Feng2020CodeBERT} as the base model for all three architectures.
All three configurations use the same CodeBERT backbone and attention-based line-scoring procedure, and we compare them as complete systems, including their respective training sets, label definitions, and checkpoint selection criteria.
The overall architecture of the evaluated approaches is illustrated in Figure~\ref{fig:overall-architecture}.

\iflatexml\placeArchitecture\fi

\subsection{Training Phase}
During fine-tuning, each LLM receives the source code of a function as input and is trained with a function-level binary label (vulnerable or non-vulnerable).
Given a training dataset containing both vulnerable and non-vulnerable functions, each architecture handles the training data as described below.

\noindent\textbf{\uline{All-in-One.}}
We fine-tune a single LLM on the entire training dataset.
All vulnerable functions are labeled positive regardless of their CWE category, and all non-vulnerable functions are labeled negative.

\noindent\textbf{\uline{MoE-Exclude.}}
For each expert, vulnerable functions belonging to its target CWE category are labeled positive, and all non-vulnerable functions are labeled negative.
Vulnerable functions outside the expert's target CWE category are excluded from its training set.
We apply this procedure to each target CWE category, fine-tuning a separate LLM for each category.

\noindent\textbf{\uline{MoE-OneHot.}}
We fine-tune one LLM per target CWE category.
For each expert, vulnerable functions belonging to its target CWE category are labeled positive.
Both non-vulnerable functions and vulnerable functions from the other target CWE categories are labeled negative.
The goal of this labeling scheme is to train each expert to detect only vulnerabilities in its target CWE category.
MoEVD, which trains experts for function-level binary vulnerability classification, also treats vulnerabilities outside an expert's target CWE group as negative examples~\cite{Yang2025MoEVD}.

\subsection{Inference Phase}
At inference time, each architecture returns a vector of scores for the candidate lines in the input function. We sum first-layer attention weights across heads and query positions to obtain a score for each token, then sum the token scores within each line.
A line is a candidate if at least one non-whitespace source token remains in the input window, which contains at most 512 tokens including the start and end tokens. These special tokens are excluded from line scoring.
Newline-only tokens contribute to the preceding line, and each newline advances the physical line number.
If truncation cuts a line partway through, its score uses only the retained tokens, and the line is labeled vulnerable if its original line index is in the ground-truth set.

\noindent\textbf{\uline{All-in-One.}}
We compute the line scores from the output of the single fine-tuned LLM.

\noindent\textbf{\uline{MoE-Exclude and MoE-OneHot.}}
We pass the same input function to every expert LLM and compute a separate line score vector for each expert.
With maximum line score routing, we take the maximum score in each vector, select the expert with the highest maximum, and return that expert's entire vector as the MoE output. We compare raw line scores and select the first expert in the evaluation order when maxima are tied.
MoEVD uses a trained router to select the top experts and combines their outputs with a weighted sum~\cite{Yang2025MoEVD}. Our approach computes line scores for every expert and uses the scores from the single expert with the highest maximum line score.

\section{Experiments}\label{sec:experiments}
This section describes the research questions, model training, dataset, and evaluation metrics.

\subsection{Research Questions}
We evaluate the three architectures and examine the behavior of the CWE-specific experts using the following research questions.

\begin{itemize}
\item \textbf{RQ1:} Does an MoE architecture improve line-level vulnerability localization performance?
\item \textbf{RQ2:} How do experts trained for specific CWE categories behave?
\end{itemize}

\subsection{Model Training}
We use the training hyperparameters from LineVul for models in all three architectures.
All-in-One on the Standard split reproduces the LineVul training method using the partitions released with LineVul.
We fine-tune on the training split, select the checkpoint with the highest validation AP, and evaluate on the test split.
Checkpoint selection uses the mean AP across the target CWEs versus non-vulnerable functions for All-in-One, AP for the assigned CWE versus non-vulnerable functions for MoE-Exclude, and AP for the assigned CWE versus the other target CWEs for MoE-OneHot.
For each model and seed, we fit a temperature by minimizing validation log loss and choose the threshold on calibrated probabilities that maximizes validation F1, using the full validation set for All-in-One and the corresponding expert-specific subset and labels for each expert.
We use the full training partition for All-in-One and apply the architecture-specific inclusion and labeling rules in Section~\ref{sec:methodology} to construct the expert training sets. We apply no additional random downsampling of vulnerable functions.

We trained each architecture on each fixed split using five random seeds. Each training run used one NVIDIA H200 NVL GPU with 141\,GB of device memory.
Across five seeds per split and both splits, fine-tuning one All-in-One model took an average of 75.7 minutes, and fine-tuning one MoE expert in the timing comparison took an average of 72.2 minutes.
For each split and seed, we summed the training times of the five MoE experts, yielding an average total of 6.02 hours across seeds and splits.

\subsection{Studied Dataset}
Following LineVul~\cite{Fu2022LineVul}, we use the BigVul dataset in our experiments. BigVul is a large-scale C/C++ vulnerability dataset constructed from real-world vulnerability-fixing commits in open-source GitHub projects.
The original Big-Vul study~\cite{Fan2020BigVul} reports 348 projects associated with vulnerability-fixing commits.
The LineVul data used in our experiments contain 188,636 functions, including 10,900 labeled as vulnerable, across 310 distinct project labels.
Because the dataset provides code before and after each vulnerability fix, it is suitable for studying both function-level vulnerability detection and line-level vulnerability localization.

We use \texttt{processed\_func} as the function text and \texttt{target} as the function-level vulnerability label.
The \texttt{flaw\_line\_index} field provides ground-truth vulnerable line labels as zero-based physical line numbers in the function text, with blank lines included in the numbering.
A missing index field is treated as an empty set of labeled lines.

The distribution of functions in the dataset is summarized in Table~\ref{tab:dataset-distribution}.
Percentages are relative to all 188,636 functions.
These counts cover the full dataset before we filter functions by CWE.

\begin{table}[t]
  \caption{Distribution of functions in the dataset}
  \label{tab:dataset-distribution}
  \centering
  \begin{tabular}{lrr}
    \toprule
    Category & Functions & Share \\
    \midrule
    Non-vulnerable & 177,736 & 94.2\% \\
    Vulnerable & 10,900 & 5.8\% \\
    \quad CWE-119 & 2,127 & 1.1\% \\
    \quad CWE-20 & 1,142 & 0.6\% \\
    \quad CWE-399 & 736 & 0.4\% \\
    \quad CWE-125 & 625 & 0.3\% \\
    \quad CWE-200 & 503 & 0.3\% \\
    \quad Other or unknown CWEs & 5,767 & 3.1\% \\
    \bottomrule
  \end{tabular}
\end{table}

We use two training, validation, and test splits.

\noindent\textbf{\uline{Standard.}}
We use the partitions released with LineVul~\cite{Fu2022LineVul}, which follow an 80\%/10\%/10\% split.

\noindent\textbf{\uline{ByProject.}}
We group functions by project and merge groups that share a CVE ID, commit ID, or exact function-text hash.
Using a fixed random seed, we greedily assign each group to a single partition to approximate an 80\%/10\%/10\% split in total functions, vulnerable functions, and counts for sufficiently represented CWEs.
The resulting training, validation, and test partitions contain 155,745, 16,465, and 16,426 functions from 114, 86, and 110 projects, respectively.
We verified that no project name, CVE ID, commit ID, or exact function-text hash was shared across partitions.

Prior work found that vulnerability detectors, including LineVul, performed better when projects overlapped between training and testing than when test projects were held out~\cite{Steenhoek2023Empirical}.
Ding et al.~\cite{Ding2025PrimeVul} likewise addressed data leakage in function-level vulnerability detection by introducing deduplication and chronological splitting in PrimeVul.
We use the ByProject split to evaluate localization on unseen projects while reducing the risk of leakage from same-project examples.

For both splits, the training, validation, and test partitions are established before any CWE-based filtering.
We use the first CWE identifier in each record's CWE field and treat the label as unknown if the field contains no CWE identifier.
We then select the five most frequent known CWE categories among vulnerable functions in each training partition.
Both splits yield the same five target CWEs.
Focusing on these categories covers 5,133 of the 10,900 vulnerable functions (47.1\%) in the full dataset while limiting the number of experts to five per MoE architecture for each split and seed.

All-in-One uses the entire training partition, including non-vulnerable functions and vulnerable functions with any CWE or an unknown CWE label.
Each MoE architecture trains one expert per target CWE using the training rules described in Section~\ref{sec:methodology}.
For MoE-Exclude, each expert uses all non-vulnerable training functions as negatives and excludes vulnerable functions outside its assigned CWE.
For MoE-OneHot, each expert uses vulnerable functions from the other target CWEs and non-vulnerable functions as negatives. Vulnerable functions outside the target set are excluded from this fine-tuning stage.

Table~\ref{tab:line-evaluation-selection} shows how we select the line-level evaluation set from each test partition. We retain vulnerable functions from the target CWEs that have at least one labeled vulnerable line among the candidate lines scored within the 512-token input window.

\begin{table}[t]
  \caption{Selection of functions for line-level evaluation.}
  \label{tab:line-evaluation-selection}
  \centering
  \begin{tabular}{@{}lrr@{}}
    \toprule
    Selection stage & Standard & ByProject \\
    \midrule
    All test functions & 18,864 & 16,426 \\
    Vulnerable functions & 1,055 & 891 \\
    In the target CWE set & 481 & 500 \\
    With an original line label & 357 & 402 \\
    With a labeled candidate line & 300 & 330 \\
    \bottomrule
  \end{tabular}
\end{table}

\subsection{Evaluation Metrics}
\noindent\textbf{\uline{RQ1: Localization Performance.}}
We compare each MoE architecture with All-in-One using Line AP, Top-1, and Top-10.
We rank the lines within each evaluated function in descending order of their predicted scores.
Line AP is the mean of the per-function average precision (AP) scores. For each function, AP sums precision weighted by the increase in recall at each distinct score threshold, treating lines with equal scores as a group. Recall is computed over the ground-truth vulnerable lines in the scored candidate set.
For example, suppose a function has 20 candidate lines with distinct scores and its two ground-truth vulnerable lines in that set rank second and fifth. The top two lines contain one ground-truth vulnerable line, giving a precision of $1/2$. The top five contain two, giving a precision of $2/5$. The AP is $(0.50 + 0.40)/2 = 0.45$.
If both vulnerable lines rank first and second, precision is $1.0$ at both ranks, giving the maximum AP of $1.0$. Line AP is $1.0$ when every evaluated function achieves this maximum.

Top-1 and Top-10 are the percentages of evaluated functions with at least one ground-truth vulnerable line among the first one and up to ten ranked candidate lines, respectively. For these metrics, ties are broken in source order.
Top-10 includes all candidate lines when there are at most ten, so it is always a hit for such functions in our evaluation because each contains at least one candidate labeled as vulnerable. This applies to 69 of 300 functions (23.0\%) on Standard and 58 of 330 (17.6\%) on ByProject.
For each metric and split, we report the arithmetic mean of the five seed-level scores.

\noindent\textbf{\uline{RQ2: Expert Behavior.}}
We examine expert behavior in terms of how the models rank lines within the same function. We compare rankings between experts within each MoE architecture and between each expert and All-in-One. We use Spearman rank correlation to measure the similarity of the full rankings and report how often the models rank the same line first. On the Standard split, we also compare Line AP by CWE between each expert and All-in-One.

For each seed and function, we align the two models' scores by source line index and compute the rank correlation, with a value of 1 indicating identical rankings. Tied scores receive average ranks, and we omit undefined correlations for functions with a single candidate line or a constant score vector. For top-ranked line agreement, ties are broken in source order. For both measures, we average equally across functions within each split and then equally across the five seeds.

The ranking comparisons use the functions selected in Table~\ref{tab:line-evaluation-selection}: 300 on Standard and 330 on ByProject. Each function belongs to one of the five target CWE categories and has at least one ground-truth vulnerable line within the 512-token input window.

\newcommand{\placeLocalization}{%
\begin{table}[t]
  \caption{Line-level localization performance averaged over five seeds.}
  \label{tab:line-localization-results}
  \centering
  \begin{tabular}{lrrr}
    \toprule
    Architecture & Line AP & Top-1 & Top-10 \\
    \midrule
    \multicolumn{4}{l}{Standard split} \\
    \hspace{0.5em}All-in-One  & 0.4697 & 35.20\% & 89.13\% \\
    \hspace{0.5em}MoE-Exclude & 0.4689 & 34.87\% & 89.13\% \\
    \hspace{0.5em}MoE-OneHot  & 0.4691 & 34.87\% & 89.07\% \\
    \midrule
    \multicolumn{4}{l}{ByProject split} \\
    \hspace{0.5em}All-in-One  & 0.4726 & 33.39\% & 87.52\% \\
    \hspace{0.5em}MoE-Exclude & 0.4721 & 33.09\% & 87.70\% \\
    \hspace{0.5em}MoE-OneHot  & 0.4719 & 33.27\% & 87.45\% \\
    \bottomrule
  \end{tabular}
\end{table}%
}
\iflatexml\else\placeLocalization\fi

\section{Results}\label{sec:results}

\newcommand{\placeExpertAP}{%
\begin{table*}[t]
  \caption{Line AP by model and evaluation CWE on Standard.}
  \label{tab:expert-line-ap}
  \centering
  \begin{tabular}{lrrrrr}
    \toprule
    & \multicolumn{5}{c}{Evaluation CWE} \\
    \cmidrule(lr){2-6}
    Model & \shortstack{CWE-119\\($n = 125$)} & \shortstack{CWE-20\\($n = 73$)} & \shortstack{CWE-399\\($n = 40$)} & \shortstack{CWE-125\\($n = 29$)} & \shortstack{CWE-200\\($n = 33$)} \\
    \midrule
    All-in-One & 0.5097 & 0.4530 & 0.5016 & 0.3703 & 0.4042 \\
    \midrule
    MoE-Exclude (CWE-119) & 0.5090 & 0.4530 & 0.5024 & 0.3700 & 0.3992 \\
    MoE-Exclude (CWE-20) & 0.5088 & 0.4527 & 0.4980 & 0.3706 & 0.4006 \\
    MoE-Exclude (CWE-399) & 0.5126 & 0.4545 & 0.5013 & 0.3701 & 0.4045 \\
    MoE-Exclude (CWE-125) & 0.5104 & 0.4509 & 0.4981 & 0.3703 & 0.4002 \\
    MoE-Exclude (CWE-200) & 0.5079 & 0.4521 & 0.5009 & 0.3679 & 0.3992 \\
    \midrule
    MoE-OneHot (CWE-119) & 0.5093 & 0.4531 & 0.5017 & 0.3703 & 0.4044 \\
    MoE-OneHot (CWE-20) & 0.5104 & 0.4526 & 0.5011 & 0.3702 & 0.4040 \\
    MoE-OneHot (CWE-399) & 0.5090 & 0.4526 & 0.5013 & 0.3703 & 0.4044 \\
    MoE-OneHot (CWE-125) & 0.5082 & 0.4531 & 0.5014 & 0.3690 & 0.4037 \\
    MoE-OneHot (CWE-200) & 0.5100 & 0.4530 & 0.5012 & 0.3703 & 0.4054 \\
    \bottomrule
  \end{tabular}
\end{table*}%
}
\iflatexml\else\placeExpertAP\fi

\subsection{RQ1: Line-Level Vulnerability Localization}
Table~\ref{tab:line-localization-results} reports line-level localization performance on 300 functions from the Standard split and 330 functions from the ByProject split.
Neither MoE architecture yielded a consistent improvement over All-in-One.
Across both splits, Top-1 accuracy decreased by $0.12$ to $0.33$ percentage points (pp) relative to All-in-One.
Changes in Top-10 accuracy ranged from a decrease of $0.07$ pp to an increase of $0.18$ pp, with the latter observed only for MoE-Exclude on ByProject.
Across both splits, the five-seed mean Line AP differences (MoE minus All-in-One) ranged from \(-0.00081\) to \(-0.00044\), and all four paired 95\% bootstrap intervals obtained by resampling test projects lay within \([-0.00300, +0.00075]\).
The results for RQ1 do not support the hypothesis that the evaluated MoE architectures consistently improve line-level vulnerability localization over All-in-One.

\iflatexml\placeLocalization\fi

\subsection{RQ2: Behavior of CWE-Specific Experts}
At the architecture level, Table~\ref{tab:line-localization-results} shows that the Line AP differences from All-in-One were also small on both Standard and ByProject.
Table~\ref{tab:expert-line-ap} compares the Line AP of each expert with that of the All-in-One model across the five CWE categories on the Standard split. Within each CWE category, Line AP varied by at most 0.0062 across models.

\iflatexml\placeExpertAP\fi

Table~\ref{tab:expert-rank-agreement} shows that the experts produced nearly identical line rankings on both splits. Mean pairwise correlations ranged from 0.9960 to 0.9976 for MoE-Exclude and from 0.9993 to 0.9996 for MoE-OneHot.
As shown in Table~\ref{tab:baseline-rank-agreement}, mean Spearman rank correlations ranged from 0.99651 to 0.99781 for MoE-Exclude and from 0.99940 to 0.99977 for MoE-OneHot across both splits.
Across both splits, top-ranked line agreement ranged from 94.61\% to 99.33\% between experts and from 96.20\% to 99.45\% between All-in-One and individual experts.
No functions were omitted from the rank-correlation analysis.
For RQ2, under the evaluated line-scoring method, using CWE-specific experts instead of a single shared model made little difference to which lines within a function were prioritized for inspection.

\begin{table}[t]
  \caption{Mean pairwise Spearman rank correlation between experts.}
  \label{tab:expert-rank-agreement}
  \centering
  \setlength{\tabcolsep}{3pt}
  \begin{tabular}{@{}crrrr@{}}
    \toprule
    & \multicolumn{2}{c}{MoE-Exclude} & \multicolumn{2}{c}{MoE-OneHot} \\
    \cmidrule(lr){2-3} \cmidrule(lr){4-5}
    Expert pair (CWE IDs) & Standard & ByProject & Standard & ByProject \\
    \midrule
    119 - 20 & 0.9972 & 0.9965 & 0.9993 & 0.9994 \\
    119 - 399 & 0.9966 & 0.9962 & 0.9993 & 0.9996 \\
    119 - 125 & 0.9976 & 0.9972 & 0.9993 & 0.9994 \\
    119 - 200 & 0.9972 & 0.9972 & 0.9993 & 0.9993 \\
    20 - 399 & 0.9968 & 0.9962 & 0.9995 & 0.9993 \\
    20 - 125 & 0.9972 & 0.9960 & 0.9994 & 0.9994 \\
    20 - 200 & 0.9969 & 0.9964 & 0.9994 & 0.9993 \\
    399 - 125 & 0.9970 & 0.9963 & 0.9994 & 0.9993 \\
    399 - 200 & 0.9971 & 0.9966 & 0.9994 & 0.9993 \\
    125 - 200 & 0.9970 & 0.9975 & 0.9994 & 0.9993 \\
    \bottomrule
  \end{tabular}
\end{table}

\begin{table}[t]
  \caption{Mean Spearman correlation of each expert with All-in-One.}
  \label{tab:baseline-rank-agreement}
  \centering
  \begin{tabular}{lrr}
    \toprule
    Expert model & Standard & ByProject \\
    \midrule
    MoE-Exclude (CWE-119) & 0.99690 & 0.99713 \\
    MoE-Exclude (CWE-20)  & 0.99751 & 0.99667 \\
    MoE-Exclude (CWE-399) & 0.99679 & 0.99700 \\
    MoE-Exclude (CWE-125) & 0.99651 & 0.99722 \\
    MoE-Exclude (CWE-200) & 0.99699 & 0.99781 \\
    \midrule
    MoE-OneHot (CWE-119) & 0.99940 & 0.99977 \\
    MoE-OneHot (CWE-20)  & 0.99964 & 0.99947 \\
    MoE-OneHot (CWE-399) & 0.99957 & 0.99954 \\
    MoE-OneHot (CWE-125) & 0.99955 & 0.99953 \\
    MoE-OneHot (CWE-200) & 0.99952 & 0.99945 \\
    \bottomrule
  \end{tabular}
\end{table}

\newcommand{\placeExpertFOne}{%
\begin{table*}[t]
  \caption{Function-level binary classification F1 scores (\%) of All-in-One and the expert models by CWE on the Standard split.}
  \label{tab:expert-function-f1}
  \centering
  \begin{tabular}{lrrrrr}
    \toprule
    Model & \shortstack{CWE-119\\($n = 197$)} & \shortstack{CWE-20\\($n = 114$)} & \shortstack{CWE-399\\($n = 58$)} & \shortstack{CWE-125\\($n = 59$)} & \shortstack{CWE-200\\($n = 53$)} \\
    \midrule
    All-in-One & 85.95 & 82.13 & 73.02 & 79.64 & 72.50 \\
    \midrule
    MoE-Exclude (CWE-119) & \textbf{87.67} & 81.06 & 75.83 & 86.33 & 81.12 \\
    MoE-Exclude (CWE-20) & 78.12 & \textbf{86.34} & 79.52 & 88.60 & 83.56 \\
    MoE-Exclude (CWE-399) & 75.13 & 80.19 & \textbf{84.07} & 85.28 & 82.69 \\
    MoE-Exclude (CWE-125) & 72.46 & 74.64 & 74.08 & \textbf{91.89} & 79.24 \\
    MoE-Exclude (CWE-200) & 72.65 & 79.15 & 77.28 & 86.14 & \textbf{87.06} \\
    \midrule
    MoE-OneHot (CWE-119) & \textbf{37.92} & 11.72 & 4.99 & 6.22 & 7.75 \\
    MoE-OneHot (CWE-20) & 7.52 & \textbf{40.42} & 8.28 & 3.87 & 9.61 \\
    MoE-OneHot (CWE-399) & 4.84 & 8.04 & \textbf{30.48} & 1.59 & 7.76 \\
    MoE-OneHot (CWE-125) & 3.79 & 1.83 & 0.61 & \textbf{49.49} & 2.22 \\
    MoE-OneHot (CWE-200) & 7.93 & 10.53 & 6.70 & 2.39 & \textbf{33.48} \\
    \bottomrule
  \end{tabular}
\end{table*}%
}
\iflatexml\else\placeExpertFOne\fi

\section{Discussion}\label{sec:discussion}

\subsection{Why CWE Specialization Did Not Consistently Improve Line Localization}
To understand why the evaluated MoE architectures did not consistently improve line-level vulnerability localization, we examine several possible explanations.

\newcommand{\placeOracle}{%
\begin{table*}[t]
  \caption{Maximum-score vs. oracle routing on the Standard split.}
  \label{tab:oracle-routing}
  \centering
  \begin{tabular}{@{}llr@{\,}lr@{\,}lr@{\,}l@{}}
    \toprule
    Architecture & Routing & \multicolumn{2}{c}{Line AP} & \multicolumn{2}{c}{Top-1} & \multicolumn{2}{c}{Top-10} \\
    \midrule
    MoE-Exclude & Maximum line score & 0.4689 & & 34.87\% & & 89.13\% & \\
    MoE-Exclude & Oracle (ground-truth CWE) & 0.4688 & ($-0.0001$) & 34.53\% & ($-0.33$\,pp) & 89.13\% & ($0.00$\,pp) \\
    \midrule
    MoE-OneHot  & Maximum line score & 0.4691 & & 34.87\% & & 89.07\% & \\
    MoE-OneHot  & Oracle (ground-truth CWE) & 0.4695 & ($+0.0004$) & 35.07\% & ($+0.20$\,pp) & 89.07\% & ($0.00$\,pp) \\
    \bottomrule
  \end{tabular}
\end{table*}%
}
\iflatexml\else\placeOracle\fi

\subsubsection{Expert Specialization}
One possible reason for the close agreement in line rankings is that the experts may not have learned to specialize in their assigned CWE categories.
A model trained following LineVul can classify a function as vulnerable or non-vulnerable and use its attention scores to rank the lines within that function.
To assess specialization, we measured function-level binary classification F1 on Standard using the experts that produced the line rankings.

For each CWE, all models use the same test set, with vulnerable functions in that CWE as positives and all 17,809 non-vulnerable functions as negatives. Vulnerable functions with other or unknown CWEs are excluded.
We apply each model's validation-selected threshold to all five CWEs for that seed and report the arithmetic mean of the five seed-level F1 scores.
For MoE-OneHot, the validation negatives used to select these thresholds were vulnerable functions from the other target CWEs.

As shown in Table~\ref{tab:expert-function-f1}, the expert assigned to each evaluation category achieved the highest F1 score within its MoE architecture in all five categories.
The corresponding MoE-Exclude expert outperformed All-in-One in all five categories.
MoE-OneHot experts scored 30.48--49.49\% on their assigned categories and at most 11.72\% on other categories.
On their assigned categories, they scored below All-in-One.

\iflatexml\placeExpertFOne\fi

Table~\ref{tab:expert-line-ap} shows that on the Standard split, the expert assigned to the evaluation CWE achieved the highest Line AP in only one of the five categories.
Table~\ref{tab:expert-rank-agreement} shows that line rankings closely agreed among experts, and Table~\ref{tab:baseline-rank-agreement} shows that the experts' rankings also closely matched those of All-in-One.
Thus, specialization in function-level classification did not consistently improve line-level vulnerability localization.
One possible explanation is that fine-tuning uses function-level labels.
Selecting and labeling training examples by CWE can change which functions an expert classifies as vulnerable while leaving the ranking of lines within a function largely unchanged.

\subsubsection{Effect of Expert Selection}
Averaged over the five seeds, maximum line score routing selected the expert assigned to the ground-truth CWE in 20.3\% and 24.4\% of functions for MoE-Exclude on Standard and ByProject, respectively. The corresponding rates for MoE-OneHot were 19.9\% and 18.3\%.
To test whether maximum line score routing could explain the localization results, we repeated the Standard evaluation with oracle routing. For each function, we selected the expert corresponding to its ground-truth CWE and used that expert's line scores. This comparison keeps the trained experts and line scoring method fixed while changing the selection rule.
As shown in Table~\ref{tab:oracle-routing}, oracle routing changed Line AP by $-0.0001$ for MoE-Exclude and $+0.0004$ for MoE-OneHot. Top-10 accuracy was unchanged for both architectures. These results suggest that errors in selecting the expert for the target CWE were unlikely to be a major factor in the localization results on Standard.

\iflatexml\placeOracle\fi
\newcommand{\placeTokenCount}{%
\begin{table}[t]
  \caption{Line ranking by attention and token count.}
  \label{tab:token-count-baseline}
  \centering
  \setlength{\tabcolsep}{3pt}
  \begin{tabular}{@{}lr@{\,}lr@{\,}lr@{\,}l@{}}
    \toprule
    Method & \multicolumn{2}{c}{Line AP} & \multicolumn{2}{c}{Top-1} & \multicolumn{2}{c}{Top-10} \\
    \midrule
    \multicolumn{7}{l}{Standard split} \\
    All-in-One & 0.4697 & & 35.20\% & & 89.13\% & \\
    Token count & \textbf{0.5158} & ($+0.0461$) & \textbf{42.67\%} & ($+7.47$\,pp) & \textbf{91.00\%} & ($+1.87$\,pp) \\
    \midrule
    \multicolumn{7}{l}{ByProject split} \\
    All-in-One & 0.4726 & & 33.39\% & & 87.52\% & \\
    Token count & \textbf{0.5023} & ($+0.0297$) & \textbf{36.06\%} & ($+2.67$\,pp) & \textbf{90.00\%} & ($+2.48$\,pp) \\
    \bottomrule
  \end{tabular}
\end{table}%
}
\iflatexml\else\placeTokenCount\fi

\subsection{Token Count as a Baseline for Line Ranking}
LineVul computes a line score by summing the attention scores of its tokens~\cite{Fu2022LineVul}. Under this aggregation, lines with more tokens contribute more terms to the sum. We therefore tested how well token count alone ranks vulnerable lines and report the comparison in Table~\ref{tab:token-count-baseline}.

\iflatexml\placeTokenCount\fi

We counted CodeBERT subword tokens per line within the 512-token input window, using the same newline handling as in attention aggregation. We ranked lines by descending token count and broke ties in source order. We evaluated this deterministic baseline and All-in-One on identical functions, candidate lines, and labels: 300 known vulnerable functions with 7,415 candidate lines on Standard and 330 with 9,290 candidate lines on ByProject. Each function belonged to one of the five target CWEs and had at least one labeled vulnerable line within the input window. We included all eligible functions regardless of binary predictions and averaged All-in-One results over five seeds.

The token-count baseline achieved higher observed values than All-in-One on all three metrics in both splits. The Line AP difference was $+0.0461$ on Standard and $+0.0297$ on ByProject. The mean within-function Spearman rank correlations between token counts and All-in-One line scores were 0.9487 and 0.9705, respectively, after averaging across functions and seeds.
The token-count baseline also outperformed All-in-One on all three metrics in each of the five seed-wise comparisons in both splits.

The three learned methods produced no ties within functions in either split across all five seeds. The token-count baseline produced ties in 94.0\% of Standard and 97.6\% of ByProject functions.
Changing the tie order could affect Top-1 hits in 12 Standard and 5 ByProject functions and Top-10 hits in 3 and 7 functions, respectively. Counting all tie-sensitive cases as misses would still leave the token-count baseline above the five-seed All-in-One mean on both metrics in both splits.
The token-count baseline's higher scores on both splits raise questions about the suitability of LineVul's attention-sum scoring for ranking lines within known vulnerable functions.
Using Detection Alignment, Pintore et al.~\cite{Pintore2026DetectionAlignment} found low agreement between attention-based line relevance scores from detectors including LineVul and the vulnerable-line labels in BigVul.

We examined whether the high rank agreement and small Line AP differences between All-in-One and the two MoE variants depended on summing token attention scores within each line.
Using the same evaluation set and trained models, we replaced the sum with the mean attention score per token, keeping the expert selected by the original sum-based scoring rule fixed for each function and seed.
Switching to mean aggregation lowered Line AP by approximately 0.20 to 0.21 for every model configuration on both splits.
Under mean aggregation, the mean within-function Spearman correlations between All-in-One and the two MoE variants ranged from 0.9760 to 0.9974 across the two splits, and the largest absolute difference in Line AP was 0.00169.
Across both BigVul splits, using separate CWE-specific experts offered little benefit over a single shared model for ranking lines within known vulnerable functions whether line scores used the sum or the mean of the token attention weights.

\subsection{Threats to Validity}

\noindent\textbf{\uline{Construct Validity.}}
Following LineVul~\cite{Fu2022LineVul}, we use line labels derived from vulnerability-fixing changes in BigVul as ground truth. Line AP and Top-$k$ accuracy measure how highly the models rank these labeled lines. A vulnerability fix may also change surrounding code, so the labels only approximate the location of the root cause.

We evaluate line-level vulnerability localization only within functions labeled as vulnerable. Existing function-level vulnerability detection methods can identify functions likely to be vulnerable~\cite{Fu2022LineVul}. Using known vulnerable functions allows us to evaluate line-level vulnerability localization independently of errors in function-level vulnerability detection.

\noindent\textbf{\uline{Internal Validity.}}
Prior work reported higher function-level vulnerability detection scores when training and test projects overlapped, highlighting the risk of leakage through same-project examples~\cite{Steenhoek2023Empirical}. To reduce this risk, we used the ByProject split, which assigns all functions from each project to a single partition.

As shown in Table~\ref{tab:expert-function-f1}, on the Standard split, the expert assigned to each evaluation CWE achieved the highest function-level F1 within its MoE architecture when distinguishing vulnerable functions of that CWE from non-vulnerable functions at the validation-selected thresholds.
Table~\ref{tab:oracle-routing} shows that replacing maximum line score routing with ground-truth CWE routing had little effect on line-level localization performance on Standard, suggesting that the routing rule was unlikely to drive the results.

\noindent\textbf{\uline{External Validity.}}
We evaluate the architectures on BigVul~\cite{Fan2020BigVul}, a dataset of C/C++ functions drawn from vulnerability-fixing commits in open-source projects.
The line-level evaluation includes only functions from the five most frequent CWE categories with at least one ground-truth vulnerable line within the 512-token input window.
Whether the findings generalize to other datasets, less frequent CWE categories, or functions whose ground-truth vulnerable lines lie entirely outside the input window remains untested.
Our main evaluation uses LineVul-style first-layer attention scoring~\cite{Fu2022LineVul}, and our sensitivity analysis varies only the aggregation of token scores within each line.
Whether the findings extend to other localization approaches, such as LineVD~\cite{Hin2022LineVD} or HySELoc~\cite{Wu2025HySELoc}, remains an open question.

\section{Conclusion}\label{sec:conclusion}
We empirically compared two MoE architectures with CWE-specific experts against a single shared model for ranking lines within known vulnerable functions on two BigVul splits.
Under LineVul-style attention scoring, neither MoE architecture consistently improved line-level localization, and the experts' line rankings closely matched those of the shared model.
Ranking by token count alone yielded higher values than the shared model on all three localization metrics in both splits.
In these settings, the observed localization results provide little support for the additional training cost of separate CWE experts.

Future work could investigate whether organizing experts around criteria such as recurring repair patterns, beyond CWE categories, improves vulnerability localization. Another direction is to use units that reflect program structure, such as statements, and design scoring methods that are less sensitive to the number of tokens on a line while still pinpointing where a fix is needed.

\section*{Acknowledgments}
This work was supported by JSPS KAKENHI Grant Number JP26K21197 and JST SPRING, Japan Grant Number JPMJSP2140.

\bibliographystyle{ieicetr}
\bibliography{reference}

\iflatexml
\section*{Author Biographies}
\else
\vspace{-10mm}
\fi
\profile[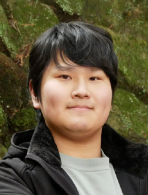]{Kazuma Yamasaki}{graduated in 2024 from the Department of Intelligent Information Engineering and Sciences, Faculty of Science and Engineering, Doshisha University. He earned his master's degree in 2025 at the Graduate School of Science and Technology, Nara Institute of Science and Technology (NAIST), where he is a doctoral student. He studies source code analysis and software security.}

\profile[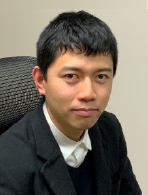]{Kazumasa Shimari}{graduated in 2017 from the Department of Information and Computer Sciences, School of Engineering Science, Osaka University. At its Graduate School of Information Science and Technology, he earned his master's degree in 2019 and Ph.D. in information science in 2022. He became an assistant professor at NAIST in 2022 and a lecturer in Wakayama University's Faculty of Systems Engineering in 2026. He studies program analysis and programming education.}

\profile[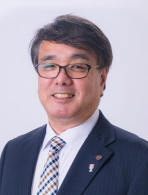]{Kenichi Matsumoto}{graduated in 1985 from the Department of Information and Computer Sciences, School of Engineering Science, Osaka University. He left its doctoral program in 1989 to become a research associate there. At NAIST, he became an associate professor in 1993 and a professor in 2001 in the Graduate School of Information Science, and a professor in the Graduate School of Science and Technology in 2018. He holds a Ph.D. in engineering and studies empirical software engineering, particularly software project data collection and use.}

\end{document}